\documentclass[aps, prd, twocolumn, amsfonts, amsmath, amssymb, superscriptaddress, showkeys]{revtex4-1}
\usepackage{graphicx}
\usepackage{caption,subcaption}
\usepackage{physics}
\usepackage{tikz,lipsum,lmodern}
\usepackage[export]{adjustbox}
\usepackage{soul}
\usepackage{xcolor}
\usepackage{rotating}
\usepackage{amsmath, amssymb}
\usepackage{float}
\usetikzlibrary{positioning, arrows.meta, calc} 
\usepackage{graphicx}
\usepackage{overpic}
\usepackage{graphicx}
 \usepackage{tcolorbox}
 \tcbuselibrary{skins} 
\usepackage{etoolbox}
\patchcmd{\thebibliography}{\section*{\refname}}{}{}{}  
\footnotesize   
\usepackage[unicode=true,pdfusetitle,
 bookmarks=true,bookmarksnumbered=false,bookmarksopen=false,
 breaklinks=false,pdfborder={0 0 0},backref=false,colorlinks=true,citecolor=blue,urlcolor=violet 
]{hyperref}
\usepackage{xcolor}
\newcommand{\orcid}[1]{\href{https://orcid.org/#1}{\includegraphics[width=10pt]{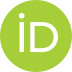}}}

\begin{document}

\title[]{Restoring propagation-resilient spatial entanglement in SPDC: detection and certification}
\author{Anit Ranjan Roy\orcid{0009-0000-2030-4296}}
\email{anit342001@gmail.com}
\affiliation{Department of Physics, Indian Institute Of Technology Kanpur, Kanpur-208016, India.}
\author{Sourav Kesharee Sahoo\orcid{0000-0003-1812-0417}}
\email{sourav.sahoo1490@gmail.com} 
\affiliation{Department of Physics, Indian Institute Of Technology Kanpur, Kanpur-208016, India.}
\author{Harshawardhan Wanare\orcid{0000-0003-3461-0336}}
\email{hwanare@iitk.ac.in} 
\affiliation{Department of Physics, Indian Institute Of Technology Kanpur, Kanpur-208016, India.}

\date{\today}

\begin{abstract}
Quantum correlations of SPDC photons in the transverse spatial basis is a valuable high dimensional resource. However, accessing this resource has remained a challenge beyond the exit surface of the nonlinear crystal as free propagation results in a shear among the spatial coordinates due to Fresnel diffraction. We demonstrate the retrieval of quantum correlation in an appropriate generalized coordinate, made accessible through fractional Fourier transform. This direct access further allows the construction of high dimensional mutually unbiased basis in the pixelated spatial domain. The high dimensional entanglement is found to be propagation invariant across multiple metrics such as entanglement of formation and mutual predictability. 

\end{abstract}
\maketitle

Quantum entanglement is a fundamental resource and forms the basis of several quantum technologies, including quantum communication \cite{bennett1992communication,bennett1993teleporting}, quantum metrology \cite{giovannetti2011advances,pirandola2018advances}, quantum sensing, and quantum imaging \cite{defienne2024advances,moreau2019imaging}. Among the various processes for generating entangled photons, the spontaneous parametric down-conversion (SPDC) has emerged as one of the most widely used techniques because it produces photon pairs with strong correlations in multiple degrees of freedom, such as energy-time \cite{PhysRevA.47.R2472,PhysRevA.54.R1,PhysRevLett.98.060503}, position-momentum  \cite{PhysRevLett.92.127903, PhysRevApplied.22.064034}, angular position-orbital angular momentum (OAM)   \cite{bhattacharjee2022propagation}, and polarization \cite{PhysRevA.50.5122,PhysRevA.49.3209}. 
Each of these degrees of freedom offer, in principle, access to a range of dimensionality of the underlying Hilbert space. However, tapping into the high-dimensional entanglement resource continues to be an experimentally challenging proposition, with unique difficulties arising in each system. 
In particular, the transverse spatial degree of freedom (DOF) provides experimentally accessible large Hilbert space for photons which can be detected in individual pixels with relative ease, thus making the SPDC platform quite attractive.

Even though the transverse spatial DOF is promising and useful in encoding information, the free-space propagation of the generated photons exhibits a strong curtailment of entanglement with distance. This propagation dependent decay of quantum correlations in the pixelated basis occurs due to fresnel diffraction experienced by both the signal and the idler photons. 
Fresnel diffraction brings forth a mixing of the conjugate transverse position and the corresponding transverse momenta, resulting in a shear. Although in principle propagation acts as a local unitary transformation on the signal and idler photons and therefore should not alter the entanglement of an isolated pure bipartite state \cite{10.1119/1.1463744}, experiments confirm the contrary. This is observed irrespective of the entanglement witness used. The experiments capturing the propagation-dependent changes in quantum correlations have been widely undertaken -  in the position-momentum representation \cite{howell2004realization, PhysRevApplied.22.064034}, and also in the angle-orbital angular momentum (OAM) representation \cite{ bhattacharjee2022propagation}, where the entanglement witnesses indicate the state becoming separable beyond a certain 
distance. Therefore, nearly all experiments, which harness the spatial entanglement, image 
the crystal exit plane ($z=0$) on to the region of 
interest, thus bypassing this degradation of correlations, and limiting its utilization as a multidimensional quantum resource. 

The extent of spatial entanglement generated  arises from the combined effects of the pump beam characteristics and the phase-matching conditions inside the nonlinear crystal \cite{PhysRevA.57.3123}. 

Since the transverse spatial variables are continuous, they naturally support high-dimensional entanglement with large Schmidt numbers, offering significant advantages for high-capacity quantum information processing \cite{Zhang:24}. However, characterizing such high-dimensional states is experimentally challenging. A full quantum state tomography would necessitate measurements in $(d+1)^2$ global product bases for a bipartite system of local dimension $d$, making it impractical as the dimensions increase. To overcome this limitation, scalable entanglement certification methods based on mutually unbiased bases (MUBs) have been developed. In particular, high-dimensional entanglement can be certified using measurements in any two chosen MUBs, avoiding the need for complete state reconstruction 
\cite{bavaresco2018measurements, Quantum}.

In this work, we introduce a propagation-adapted framework that allows access to the seemingly lost entanglement between the signal and idler photons in the transverse position and momentum basis. The protocol is  based on implementing a propagation dependent fractional Fourier transform (FrFT) order \cite{PhysRevA.83.052325,FrFTbook}, which effectively rotates the conjugate variables suitably in the phase space, to create an appropriate set of generalized position and momentum variables. We demonstrate that, in these rotated bases, the spatial correlations remain intact and sharp, akin to the generated correlations at the crystal plane. We also compare a few entanglement detection metrics in the standard basis and the FrFT based generalized bases and all metrics consistently exhibit the constancy of entanglement.
\begin{figure*}[t]
    \centering    \includegraphics[width=0.9\textwidth]{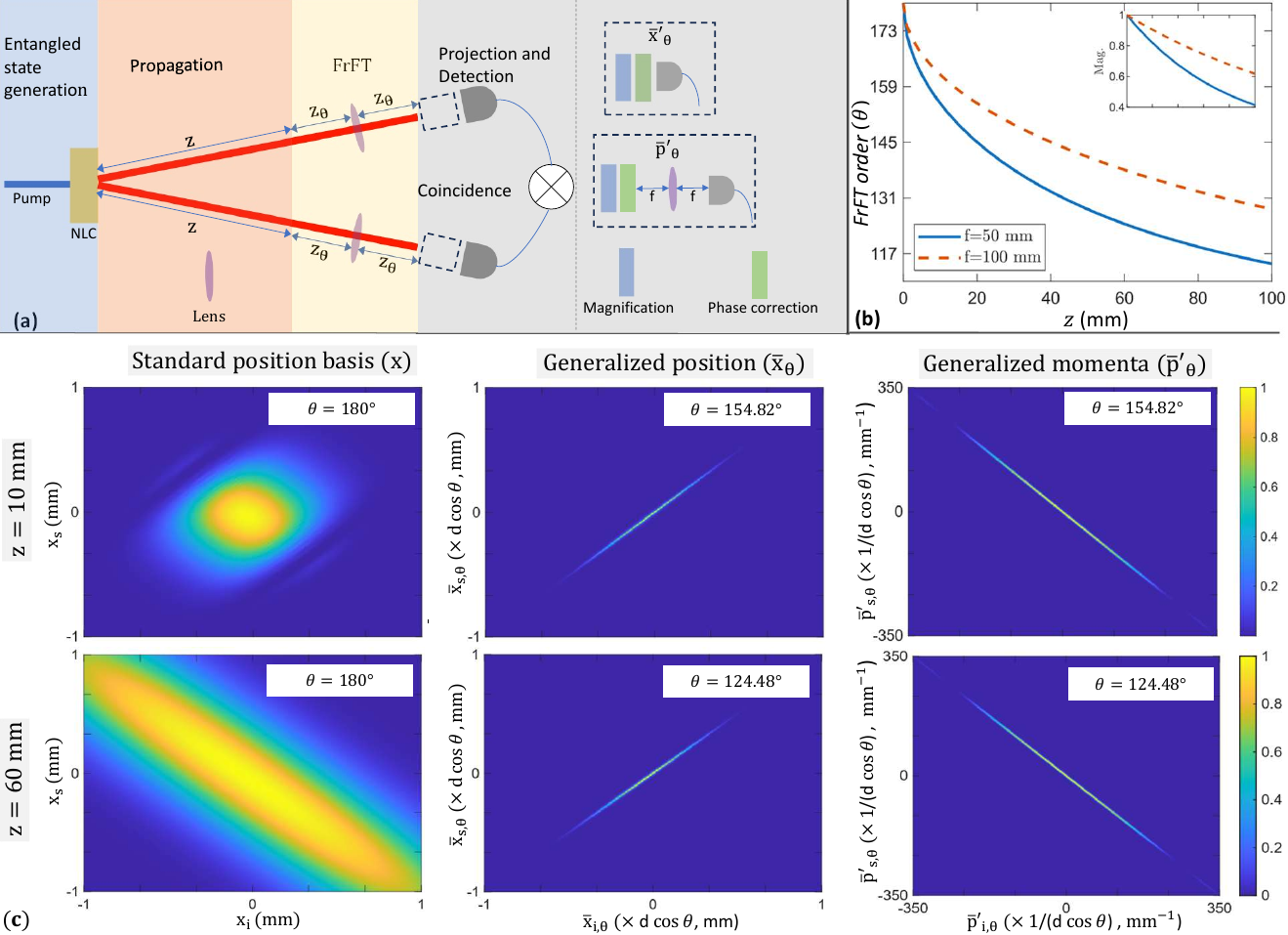}
    \caption{(a) Experimental arrangement for measurement in phase-space rotated basis. The shaded regions demarcate sequentially the generation, propagation, FrFT and detection. The detection in the generalized position/momentum basis involves magnification and phase-correction as discussed in the text 
    (dashed boxes). (b) FrFT order $(\theta)$ as a function of propagation ($z$). The inset shows the required magnification. (c) The two-photon correlation in the standard position basis (left column) and in the rotated basis, generalized position/momentum (central/right column), at a propagation distance of $z=10$ mm (top row) and $z=60$ mm (bottom row).}.
    \label{fig:1}
\end{figure*}
We consider type-1 degenerate SPDC from a non-linear crystal pumped by a coherent monochromatic field.  The pump is taken to be a radially symmetric Gaussian field with the beam waist located at the crystal exit plane $z=0$. The generated biphoton state is governed by the phase matching condition which has a $Sinc^2$ dependence along the propagation direction.  On undertaking a Gaussian approximation for the phase-matching function, the biphoton state at the crystal plane can be expressed analytically in the transverse position basis as\cite{PhysRevLett.92.127903,Edgar2012} 
\begin{equation}
\begin{aligned}
\Psi_0(x_s,x_i)=A
\exp\left[
-\frac{(x_s-x_i)^2}{4\sigma^2}
-\frac{(x_s+x_i)^2}{4w_0^2}
\right].
\label{eq.1}
\end{aligned}
\end{equation}
Here, $w_0$ is beam waist and $\sigma=\sqrt{\frac{0.455L\lambda_p}{2\pi}}$, $L$ is crystal length and $\lambda_p$ is wavelength of the pump. Note, that all our results continue to hold without undertaking the gaussian approximation and are not constrained to the collinear geometry. 

The probability distribution function is given by 
$P(x_s,x_i)=\abs{A}^2\exp\left[
-\frac{(x_s-x_i)^2}{2\sigma^2}
-\frac{(x_s+x_i)^2}{2w_0^2}
\right].$
For \(\sigma\ll w_0\), this distribution is strongly localized along \(x_s=x_i\), demonstrating the strong transverse position correlation of the signal and idler photons at the crystal plane.

Under free-space propagation, each photon undergoes Fresnel evolution. The propagated biphoton wavefunction can therefore be written as \cite{Schneeloch_2016,chatterjee2025tracking}
\begin{equation}
\begin{aligned}
&\Psi(x_s,x_i;z)
=
\hat{R}[z,\lambda]_{x_s}\,
\hat{R}[z,\lambda]_{x_i}\,
\Psi_0(x_s, x_i), \\[1ex]
&=
\mathcal{N}(z,k)\,
\exp\!\left[
-\frac{({x}_s-{x_i})^2}
       {4\left(\dfrac{i z}{k}+\sigma^2\right)}
-\frac{(x_s+x_i)^2}
       {4\left(\dfrac{i z}{k}+w_0^2\right)}
\right],
\label{psi}
\end{aligned}
\end{equation}
where, ${\hat{R}}[z,\lambda]$ is the Fresnel operator\cite{goodman1988introduction} and $\mathcal{N}(z,k)$ is the distance dependent normalization constant. As the biphoton propagates in free space, its strong position-correlation structure becomes progressively degraded in the position basis \cite{bhattacharjee2022propagation}. This raises the question of whether the apparent loss of correlation in the position basis reflects a change in the observed quadrature or there is an intrinsic loss of the underlying correlations. A more appropriate description arises by considering a rotated set of quadratures in phase space. The FrFT provides a natural extension of the Fourier transform allowing access to intermediate rotated representations between the position and momentum planes \cite{PhysRevA.94.012303,FrFTbook}.  Thus, varying the FrFT order continuously rotates the measured quadrature in phase space. In order to accomplish the above, we first introduce appropriate  dimensionless position and momentum variables , and the rotated quadratures can be defined as
\begin{equation}
\bar{x}_{\theta}
=
\bar{x}\cos\theta
+
\bar{p}\sin\theta,~
\bar{p}_{\theta}
=- \bar{x}\sin\theta +
\bar{p}\cos\theta.
\label{roated basis}
\end{equation}
Here $\bar{x}=x/d$ and $\bar{p}=pd$, where $d$ is scaling parameter with dimension of length. The rotated quadratures $(\bar x_\theta, \bar p_\theta )$ can be accessed by applying FrFT of order \(\theta\) to each photon's respective transverse coordinates, thus
\begin{equation}
\begin{aligned}
\Psi_{\theta} (\bar{x}_{s,\theta},\bar{x}_{i,\theta};z)
= &\\ \iint 
d\bar{x}_s
d\bar{x}_i &
K_{\theta}(\bar{x}_{s,\theta},\bar{x}_s)
K_{\theta}(\bar{x}_{i,\theta},\bar{x}_i)
\Psi(\bar{x}_s,\bar{x}_i;z),
\label{eq:frft}
\end{aligned}
\end{equation}
The FrFT kernel is defined as:
\begin{equation}
\begin{aligned}
K_{\theta}(\bar{x}_{\theta},\bar{x})=
A_{\theta}
\exp\left[
i\frac{\cot\theta}{2}
\left(
\bar{x}_{\theta}^{2}
+
\bar{x}^{2}
\right)
-i\frac{\bar{x}_{\theta}\bar{x}}
{\sin\theta}
\right], 
\label{eq:kernel}
\end{aligned}
\end{equation}
 where,  $A_{\theta}=-i e^{i\theta/2}/(2\,\pi\,\abs{\sin{\theta}})$.

The FrFT can be physically implemented using a single lens placed symmetrically between the input and output planes. For a lens of focal length \(f\), an FrFT of order \(\theta\) is obtained when the lens is positioned at a distance \(z_\theta=2f\sin^2(\theta/2)\) from the input plane and the output (FrFT) obtained at the same distance behind the lens. 
This physical implementation using a lens fixes the parameter $d=\sqrt{f\sin\theta/k}$, where $k=2\pi/\lambda_{s,i}$ \cite{PhysRevA.83.052325,FrFTbook}. The FrFT order required to undo the effects of propagation becomes $z$ dependent,  as  $z= f\sin(\theta)/m^2$. The parameter $m$ is identified below, and it helps map the FrFT transformed state at the distance $z$ to the initial state at $z=0$.
It may be noted that for the range of $z \rightarrow (0 < z\le \infty$), the order of the FrFT  is limited to the range ($\pi >\theta\geq\pi/2$).
Hence, the non-dimensionalized position variables $\bar{x}_{s,i}= \frac{1}{m}\sqrt{\frac{k}{z}}~{x}_{s,i}$. In terms of the dimensionless variables, Eq.~\ref{psi} becomes
\begin{equation}
\Psi(\bar{x}_s,\bar{x}_i;z) = \mathcal{N}(z,k) \exp \left[ -\frac{(\bar{x}_s-\bar{x}_i)^2}{4\sigma_-'^2} -\frac{(\bar{x}_s+\bar{x}_i)^2}{4\sigma_+'^2} \right]
\label{eq:psi_fresnel}
\end{equation}
where, $\sigma'_- = \frac{1}{m} \sqrt{\frac{k \sigma^2}{z} + i},$ and $ \sigma'_+ = \frac{1}{m} \sqrt{\frac{k w_0^2}{z} + i}$.

The FrFT is performed (as in Eq.~\ref{eq:frft}) on the biphoton wavefunction (Eq.~\ref{eq:psi_fresnel}) at $z$ resulting in (see End matter~\ref{app:a}),
\begin{equation}
\begin{aligned}
\Psi_{\theta}(\bar{x}_{s,\theta},\bar{x}_{i,\theta};z) =\mathcal{N}_\theta &\exp\Bigg[\frac{1}{2}\left[\frac{i\cot\theta-\sigma_+'^2}{1-i\sigma_+'^2}\right](\bar{x}_{s,\theta}+\bar{x}_{i,\theta})^2\Bigg]\\
&~\exp\Bigg[\frac{1}{2}\left[\frac{i\cot\theta-\sigma_-'^2}{1-i\sigma_-'^2}\right](\bar{x}_{s,\theta}-\bar{x}_{i,\theta})^2\Bigg].
\label{eq:psi_theta_1}
\end{aligned}
\end{equation}
We identify the above parameter $m$ as $m^2=-\cot\theta$, expand the expressions of $\sigma_\pm'$ and rearrange the terms to obtain 
\begin{equation}
    \begin{aligned}
        &\Psi_{\theta}(\bar{x}_{s,\theta},\bar{x}_{i,\theta};z) =\mathcal{N_\theta}~\exp\Bigg[-\frac{i} {2}\tan\theta(\bar{x}_{s,\theta}^2+\bar{x}_{i,\theta}^2)\Bigg] \times\\
&\exp\left[
-\frac{(d~\bar{x}_{s,\theta}-d~\bar{x}_{i,\theta})^2}{4\sigma^2\cos^2\theta}
-\frac{(d~\bar{x}_{s,\theta}+d~\bar{x}_{i,\theta})^2}{4w_0^2\cos^2\theta}
\right],
\label{eq:final_psi}
    \end{aligned}
\end{equation}
where $\mathcal{N}_{\theta}$ is the normalization in the rotated basis. 
Note, the resulting wavefunction  in Eq.~\ref{eq:final_psi}, is the 
wavefunction $\Psi_0(x_s,x_i)$ at $z=0$ with rescaled coordinates as    $\Psi_0\left( {\bar{x}_{s,\theta}}/{\cos\theta},{\bar{x}_{i,\theta}}/{\cos\theta}\right)$ at $z$. The coordinates are demagnified by the factor of $\cos \theta$, and the wavefunction has   
an overall quadratic phase factor.

The  FrFT implementation need not necessarily be realized 
through a single lens protocol described above. In effect, the FrFT 
order $\theta$ necessary at the propagation distance 
$z$ is dictated by the following relation which incorporates the scaling $d$ as well,   
\begin{equation}
     \tan \theta = -\frac {z} { d^2k} ,\qquad \pi >\theta\geq\pi/2.
    \label{eq:theta_z}
\end{equation}

 In Fig.~\ref{fig:1} (b) we plotted $\theta$ as function of $z$ for different focal lengths. In the inset, Magnification is plotted as a function of $z$.

The relation in Eq.~\ref{eq:theta_z} determines the angle of the rotated quadrature required to recover the initial correlation structure at a given propagation distance. However, recovery of the correlation in the rotated quadrature alone does not establish complete state retrieval. From Eq.~\ref{eq:final_psi}, the recovered state contains a residual quadratic phase and a \(\theta\)-dependent coordinate scaling. While the quadratic phase does not modify the position-space probability distribution, it affects the conjugate-quadrature representation. Therefore, both effects must be compensated to recover the complete state.

To this end, we employ the composite optical operation shown in Fig.~\ref{fig:1} (a). A phase mask compensates the quadratic phase in Eq.~\ref{eq:final_psi}, followed by de-magnification which is $\theta$ dependent. These two operations can be undertaken in any order. 
The resulting state is akin to the biphoton state at \(z=0\) in the rotated basis, up to an overall normalization. 
Finally, a Fourier-transform operation provides the state in the two-photon conjugate quadrature ($\bar{p}'_{s,\theta}$,\,$\bar{p}'_{i,\theta}$), with
\[\bar{p}'_{s, i;\theta} = \bar{p}_{s, i;\theta} - \frac{\sin2 \theta}{4} \bar{x}_{s,i;\theta}.\] 
\begin{figure}[t!]
\centering
\includegraphics[width=1\columnwidth]{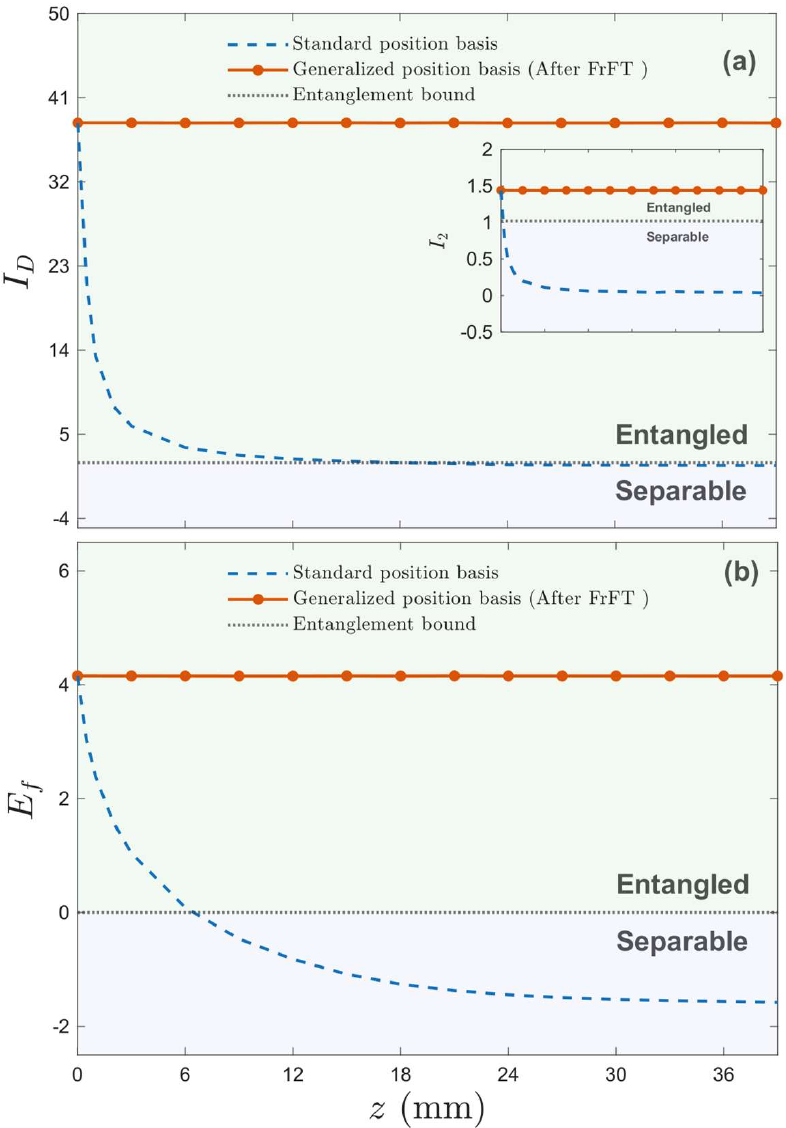}
\caption{
(a) Mutual predictability, $I_{m=D}$ as a function of propagation distance $z$. The inset corresponds to $I_{m=2}$. (b) Entanglement of formation $E_f$ as a function of $z$. Note, the $z$ invariance in the rotated basis.}
\label{fig:entanglement_results}
\end{figure}
For numerical calculation we set the experimental parameters to be $L=1$ mm, $\lambda_p=405$ nm, $w_0=388\,\mu$m, we use only the thin lens approximation for  \cite{goodman1988introduction}  lens with focal length $f=50$ mm. The phase matching condition has not been approximated to a gaussian, as necessary for the double gaussian 
wavefunction (Eq.~\ref{eq.1}) at $z=0$. In Fig.~\ref{fig:1} (c) first column, we plot $P(x_s.x_i;z)$ for $z=10$ mm,and $z=60$ mm. In second column we plot the corresponding $\abs{\Psi_\theta}^2$ at the respective FrFT order dictated by Eq.~\ref{eq:theta_z}. And in third column we plot the  corresponding PDs in $\bar p_{\theta}'$ basis as defined above. 

We note that Mutually Unbiased Bases (MUBs) can be used for characterizing entanglement. The MUB-based entanglement metrics fail, on propagation,  in the standard measurement scheme; however,  an appropriate phase-space rotated bases described above restores the original entanglement produced at $z=0$ and remains invariant with propagation.     

\begin{figure}[tbh]
    \centering
    \includegraphics[width=0.5\linewidth]{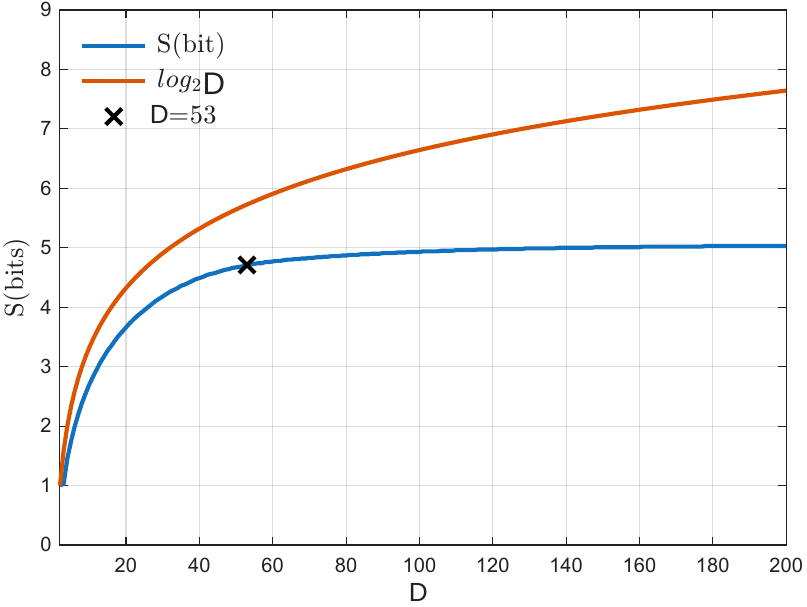}
        \caption{Entanglement entropy vs $D$}  \label{fig:entropy}
\end{figure}

We use the prescription given by Wooters and Fields \cite{WOOTTERS1989363} to construct a complete set of $D+1$ MUBs in the $D$-dimensional Hilbert space by discretizing the transverse spatial DOF of photon pairs to generate spatially entangled qudits \cite{PhysRevLett.94.220501,Lee:19,G_mez_2021}.  We project our propagated biphoton state into a pixel basis of dimension $D=53$ (see End Matter~\ref{app:b} Fig.~\ref{fig:entropy}). It has  been shown earlier that optimization of spatial modes,
including macro-pixel geometries, can improve entanglement certification through MUB based measurements \cite{bavaresco2018measurements, Quantum} at the crystal exit plane. Beyond the $z=0$ plane, such macro-pixelization does little to recover entanglemet in the spatial basis. Apart from the magnification and phase correction described above, no propagation dependent correction to macro-pixelization is warranted in our scheme. 

We use the mutual predictability ($C_{k,k}$) based entanglement criteria for the biphoton state \cite{753k-qwf4,PhysRevA.86.022311} (see End matter~\ref{app:b}),
\begin{equation}
    I_{m}
= \sum_{k=0}^{m-1} C_{k,k} \le 1 + \frac{m-1}{D}.\label{eq:imbound}
\end{equation}

We present in Fig.~\ref{fig:entanglement_results} (a)  the computed values of $I_{m}$ for $m = D$ and $m= 2$,  at different propagation distances, excluding the standard basis for the spatially entangled photon pairs. The blue (dashed) curve is for the standard  basis, whereas the orange (solid-circle) line is for the rotated basis.  While the MUB's constructed on the standard basis cross the entanglement bound on propagation, while those on the rotated basis remain invariant and within the entanglement bound.  The inset presents  $I_2$ (sum of any two $C_{k, k}$ of the respective MUBs) 
exhibiting similar propagation invariance.

We also evaluate the minimum of the entanglement of formation ($E_{f}$) \cite{RevModPhys.89.015002,2011326.2011329}, which is a well known entanglement quantifier for bipartite states. 
In Fig.~\ref{fig:entanglement_results} (b), we plot the propagation dependent $E_{f}$. Again, the blue (dashed) curve representing $E_{f}$ in the standard x-p basis becomes negative on propagation. While the orange  (solid-circles) line representing $E_{f}$ in $\bar{x}_{\theta}-\bar{p}'_\theta$ basis remains positive as well as constant for all $z$. Thus, the propagation-invariant entanglement certification has been demonstrated using mutual predictability as well as through the entanglement of formation.

The initial quantum correlations at the crystal plane get shelved into an inaccessible spatial domain due to Fresnel diffraction. We propose a propagation dependent FrFT protocol to retrieve these correlations. We successfully sieve out the natural combination of the conjugate spatial coordinates, namely $\bar x_{\theta}$ and $\bar p'_{\theta}$ where quantum entanglement becomes accessible again. We further construct a set of MUBs, which allows direct entanglement certification and characterization through mutual predictability; and  also present the $E_{f}$ as an independent metric for entanglement certification. We believe, the propagation invariant nature of these metrics sets the stage for an accessible  high-dimensional  quantum resource, namely the  spatially pixelated Hilbert space.

\bibliographystyle{ieeetr}
\bibliography{Reference.bib}
\clearpage
\onecolumngrid

\begin{center}
{\Large \bf End Matter}
\end{center}
\section{Performing the FrFT integral}
\label{app:a}
The wavefunction in Eq.~\ref{eq:psi_fresnel} can be recast as: $\Psi(\bar{x}_s,\bar{x}_i,\bar{z})
=
N
\exp\left[
-a\,(\bar{x}_s^2+\bar{x}_i^2)\,
b\,\bar{x}_s\bar{x}_i
,\right]$
where 
 $a=
\frac{1}{4\sigma_-^{'2}}
+
\frac{1}{4\sigma_+^{'2}},$
and $b=
2\left(
\frac{1}{4\sigma_+^{'2}}
-
\frac{1}{4\sigma_-^{'2}}
\right)$.

Using the following matrices $\bold{X}=
\begin{pmatrix}
\bar{x}_s\\
\bar{x}_i
\end{pmatrix}$,
$\bold{X}_{\theta}=
\begin{pmatrix}
\bar{x}_{s,\theta}\\
\bar{x}_{i,\theta}
\end{pmatrix}$,
$\bold{I}=
\begin{pmatrix}
1 & 0\\
0 & 1
\end{pmatrix}$
 and 
$\bold{M}=
\begin{pmatrix}
2a & b\\
b & 2a
\end{pmatrix}$
the wavefunction can be further written as : \[ \Psi(\bar{x}_s,\bar{x}_i,\bar{z})
=
N(z,k)
\exp\left(
-\frac{1}{2}\mathbf{X}^{T}\mathbf{M}\mathbf{X}
\right).\]
Similarly, the FrFT kernel Eq.~\ref{eq:frft} in two dimensions is expressed as:
\begin{equation}
K_\theta(\mathbf{X}_{\theta},\mathbf{X})
=
A_\theta^2
\exp\left[
\frac{i}{2}\mathbf{X}_{\theta}^T(\cot\theta\,\bold{I})\mathbf{X}_{\theta}
+
\frac{i}{2}\mathbf{X}^T(\cot\theta\,\bold{I})\mathbf{X}
-
i\,\csc\theta\,\mathbf{X}_{\theta}^T\mathbf{X}
\right].
\end{equation}
The FrFT operation on signal and idler is,
\begin{align}
\hat{\mathcal{F}}_{\bar{x}_{s,\theta}}
\hat{\mathcal{F}}_{\bar{x}_{i,\theta}}
\,
\Psi(\bar{x}_s,\bar{x}_i,z)
&=
A_\theta^2N(z,k)
\int
\exp\left[
-\frac{1}{2}\mathbf{X}^T\bold{M}\mathbf{X}
\right]
\nonumber\\
&\qquad\times
\exp\left[
\frac{i}{2}\mathbf{X}_{\theta}^T(\cot\theta\,\bold{I})\mathbf{X}_{\theta}
+
\frac{i}{2}\mathbf{X}^T(\cot\theta\,\bold{I})\mathbf{X}
-
i\,\csc\theta\,\mathbf{X}_{\theta}^T\mathbf{X}
\right]
d\mathbf{X}\nonumber\\
&= A_\theta^2 \,N(z,k)
\exp\left[
\frac{i}{2}\mathbf{X}_{\theta}^T(\cot\theta\,\bold{I})\mathbf{X}_{\theta}
\right]\times
\int
\exp\left[
-\frac{1}{2}
\left(
\mathbf{X}^T\bold{A}\mathbf{X}
+
\bold{J}^T\mathbf{X}
\right)
\right]
d\mathbf{X}
\end{align}
where, 
\[ \,\bold{A}
=
\bold{M}-i\cot\theta\,\bold{I},
\qquad
\bold{J}
=
2i\,\csc\theta\,\mathbf{X}_{\theta}. \]
We use the multidimensional Gaussian identity,
\begin{equation}
\int
\exp\left[
-\frac12
\left(
\mathbf{X}^T\bold{A}\mathbf{X}
+
\bold{J}^T\mathbf{X}
\right)
\right]
d\mathbf{X}
=
\frac{2\pi}{\sqrt{\det A}}
\exp\left[
\frac18
\bold{J}^T\bold{A}^{-1}\bold{J}
\right],
\end{equation}
to obtain
\begin{align}
\hat{\mathcal{F}}_{\bar{x}_{s,\theta}}
\hat{\mathcal{F}}_{\bar{x}_{i,\theta}}
\,
\Psi
&=
A_\theta^2 \,N(z,k)
\frac{2\pi}{\sqrt{\det \mathbf{A}}}
\exp\left[
\frac{i}{2}\mathbf{X}_{\theta}^T(\cot\theta\,\bold{I})\mathbf{X}_{\theta}
\right]
\times
\exp\left[
-\frac12
\csc^2\theta\,
\mathbf{X}_{\theta}^T\mathbf{A}^{-1}\mathbf{X}_{\theta}
\right].
\end{align}
Finally, rearranging and putting the expressions of $\bold{A}$ and $\bold{A}^{-1}$  we obtain Eq.~\ref{eq:psi_theta_1}.

The quadratic phase in Eq.~\ref{eq:final_psi} is  corrected  through  the unitary operator in joint signal-idler Hilbert space with $\bold{U}_{s,\theta}\otimes \bold{U}_{i,\theta}=\exp{\frac{i}{4}\sin2\theta_s\,\hat{\bar{x}}_{s,\theta}\,\hat{\bar{x}}_{s,\theta}}\exp{\frac{i}{4}\sin2\theta_i\,\hat{\bar{x}}_{i,\theta}\,\hat{\bar{x}}_{i,\theta}}.$
The two operators $\hat{\bar{x}}_{s,\theta}$ and $\hat{\bar{x}}_{i,\theta}$ remain invariant under the unitary transformation: \[\hat{\bar{x}}_{s,\theta}\otimes\hat{\bar{x}}_{i,\theta}=\bold{U}_{s,\theta}^{\dagger} \otimes \bold{U}_{i,\theta}^{\dagger}({\hat{\bar{x}}_{s,\theta}\otimes \hat{\bar{x}}_{i,\theta}})\bold{U}_{s,\theta}\otimes \bold{U}_{i,\theta}.\]
However, the conjugates of $\hat{\bar{x}}_{s, i; \,\theta}$ which are $\hat{\bar{p}}_{s,i;\,\theta}$ change under the unitary operation as: 
\begin{equation}
    \bold{U}_{s,\theta}^{\dagger} \otimes \bold{U}_{i,\theta}^{\dagger}\left({\hat{\bar{p}}_{s,\theta}\otimes \hat{\bar{p}}_{i,\theta}}\right)\bold{U}_{s,\theta}\otimes \bold{U}_{i,\theta}=\left({\hat{\bar{p}}_{s,\theta}}-\frac{\sin2\theta_s}{4}{\hat{\bar{x}}_{s,\theta}}\right)\otimes \left({\hat{\bar{p}}_{i,\theta}}-\frac{\sin2\theta_i}{4}{\hat{\bar{x}}_{i,\theta}}\right).   
    \label{appeq:conj_momenta}
\end{equation}

\section{Mutually Unbiased Basis}
\label{app:b}

The  choice of dimension ($D = 53$) for MUB calculation is guided by the entanglement entropy $S$, of the reduced density matrix for signal or idler, that saturates near the dimension between  $ D \approx 50-60$, where $S=-\sum_i \lambda_i \log_2 \lambda_i$, where $\lambda_i$'s are the eigenvalues.  The  $D=53$ is the first prime number in that range. Physically,  this is dictated by the pump and crystal parameters.
\\

In a $D$-dimensional Hilbert space $\mathcal{H} = \mathbb{C}^D$, a set of orthonormal bases $
\mathcal{B}_k =\{\, |i_k\rangle \,\} = \{\, |0_k\rangle, \ldots, |(D-1)_k\rangle \,\}
$ is called mutually unbiased \cite{DURT_2010,WOOTTERS1989363} if and only if 
\begin{equation}
|\braket{i_k}{j_l}|^2 = \frac{1}{D},
\qquad \forall\, i,j \in \{0,\ldots,D-1\}, 
 k \neq l.
\label{eq:MUB}
\end{equation}
In a Hilbert space of prime-power dimension D, a complete set of D+1 mutually unbiased bases can be constructed using the Wooters-Field basis:
\begin{equation} \ket{j}_k=\frac{1}{\sqrt{d}}\sum_{m=0}^{D-1}\omega^{jm+km^2}\ket{m},\qquad \omega=\exp\!\left(\frac{2\pi i}{D}\right), \label{eq:wooters} \end{equation}
where $\omega$ is the principal complex $D^{th}$ root of unity, 
$k \in \{0,\dots,D-1\}$ labels the chosen basis, 
and $j \in \{0,\dots,D-1\}$ labels the basis elements.

In a pure bipartite system AB, where the measurement in each of the two subsystems can have $D$ different outcomes, mutual predictability \cite{753k-qwf4,PhysRevA.86.022311} is defined as:

\[ C_{k,k}=\sum_{i=0}^{D-1} 
\mathrm{Pr}(i,i |\mathcal{B}_k,\mathcal{B}_k)
\label{eq:mut_pred}
,\] 
where $\mathrm{Pr}(\alpha,\beta|A,B)$ denotes the probability of
obtaining outcome ($\alpha,\beta$) given a joint measurement in A and B. For completely uncorrelated outcomes, $C_{k,k}=\frac{1}{D}$, whereas $C_{k,k}=1$ corresponds to perfect correlation. The total predictability over $m$ mutually unbiased bases along with the separability bound can be expressed as in Eq.~\ref{eq:imbound}.
\end{document}